\documentclass[pre,aps,twocolumn,superscriptaddress]{revtex4-2}

\usepackage{amsmath}
\usepackage{amssymb}
\usepackage{mathtools}
\usepackage{bm}
\usepackage{graphicx}
\usepackage{subfigure}
\usepackage{xcolor}
\usepackage{microtype}
\usepackage[hidelinks]{hyperref}

\begin{document}

\title{Maximum-density tree-packing configurations in hypercubic lattices}

\author{Yejia Chen}
\email{chenyejia@itp.ac.cn}
\affiliation{
  Institute of Theoretical Physics, Chinese Academy of Sciences, Zhong-Guan-Cun East Road 55, Beijing 100190, China
}
\affiliation{
  School of Physical Sciences, University of Chinese Academy of Sciences, Beijing 100049, China
}

\author{Hai-Jun Zhou}
\email{zhouhj@itp.ac.cn}
\affiliation{
  Institute of Theoretical Physics, Chinese Academy of Sciences, Zhong-Guan-Cun East Road 55, Beijing 100190, China
}
\affiliation{
  School of Physical Sciences, University of Chinese Academy of Sciences, Beijing 100049, China
}
\affiliation{
Institute for Advanced Physical Studies, Zhejiang University, Hangzhou 310027, China
}

\date{\today}

\begin{abstract}
We investigate densest packing configurations of kinetically constrained lattice systems. Sites are allowed to change state only when they have at most one occupied nearest neighbor, so the occupied sites have no chance of forming closed loops and they organize into tree-shaped connected components. We prove that the upper-bound density $D/(2 D-1)$ of occupied sites is achievable in $D$-dimensional hypercubic lattices. The maximum-density tree-packing configurations in $D\geq 3$ show long-range crystalline order with broken symmetry between the two nested sublattices. This crystalline order persists in  $m$-layered square lattices down to $m=2$, but the crystalline phase is dominated by the degenerate  sublattice-symmetric phase in the one-layered square lattice ($D=2$).  We confirm the generality of these results in some other lattice systems. This work helps us gain deeper understanding on the thermodynamic properties of kinetically constrained spin systems.
\end{abstract}

\maketitle

The lattice tree-packing problem is an extension of the celebrated hard-core sphere packing (or independent set) problem~\cite{Gaunt-Fisher-1965, Baxter-1980, Hartmann-Weigt-2003, LiuEtAl2026}. There is no excluded-volume effect, so nearest-neighboring lattice sites are  allowed to be simultaneously occupied in tree-packing configurations; the only requirement is that the occupied sites should not form closed loops in the lattice. The loop-free connected components can be very different in shape and size. The tree-packing problem is equivalent to the decycling (or feedback vertex set) problem of computer science: all the possible closed loops of the lattice are intersected by the set of empty sites~\cite{BeinekeVandell1997, Bau-Wormald-Zhou-2002}. In physical fields, the tree-packing problem is closely related to the self-assembly and packing of branched linear polymers~\cite{Yu-etal-2006, Chremos-Douglas-2019}. This problem also naturally arises in the Fredrickson--Andersen kinetically constrained spin systems~\cite{FredricksonAndersen1984, RitortSollich2003, Perrupato-Rizzo-2023, HartarskyMartinelliToninelli2023}, in which lattice sites are temporarily blocked from flipping states if they are jammed by $K$ or more occupied nearest-neighboring sites. If the threshold value $K=2$, then all the microscopic occupation configurations which are kinetically accessible starting from the all-empty initial configuration must be free of any closed loop of occupied sites~\cite{Zhou-2024}. 

Because the loop-absence requirement is a global and topological constraint, the thermodynamic properties of the tree-packing problem are very difficult to investigate. Prior theoretical efforts have succeeded only in treating this constraint approximately~\cite{Zhou2013FeedbackVertexSet, Qin-etal-2016}. Very recently, equilibrium tree-packing configurations of periodic simple cubic lattices were sampled by an efficient Monte Carlo algorithm~\cite{Zhou2026TreePacking}. When the density of occupied cites increases to certain critical value by decreasing the chemical potential, it was found that the symmetry between the two nested face-centered cubic sublattices breaks down spontaneously, with one sublattice being more densely occupied than the opposite sublattice. This spontaneous emergence of long-range crystalline order is a continuous phase transition, but it may not belong to the same universality class of the ferromagnetic Ising model, and it is absent in the two-dimensional square lattice system. This numerical work strongly confirmed that microscopic kinetic rules can have significant thermodynamic effects, but it left open why this spontaneous symmetry-breaking requires dimensionality to be $D > 2$ and what drives this phase transition. 

Here we analytically investigate densest tree-packing configurations in $D$-dimensional simple hypercubic lattices. By explicit construction we prove that the occupation density upper-bound $D/(2 D - 1)$ is achievable in sufficiently large lattices. There are two maximum-density tree-packing phases in the $D=2$ square lattice system: in the sublattice-symmetric phase the occupied sites are equally distributed in the two nested sublattices, in the sublattice-symmetry-broken phase all the sites of one sublattice are occupied while those of the opposite sublattice are largely empty. The entropy of the symmetric phase is much larger than that of the symmetry-broken phase, so the symmetric phase is dominant. This property is qualitatively distinct from that of the $D=2$ maximum-density hard-core packing which has long-range crystalline order~\cite{Gaunt-Fisher-1965,Baxter-1980}. For the $D \geq 3$ systems, we find that the symmetric phase is absent; all the maximum-density tree-packing configurations belong to the sublattice-symmetry-broken phase. This long-range crystalline order within one sublattice is caused by a microscopic mechanism of local-bias propagation. These qualitative conclusions hold also in the $D=2$ triangular lattice system and the $D\geq 3$ body-centered hypercubic lattice systems. If one or more layers are added to the square lattice to make it quasi-two-dimensional, long-range crystalline order emerges in \emph{all} the maximum-density tree-packing configurations.

The present work help us better understand why the $K=2$ kinetic constraint of the Fredrickson--Andersen model can induce crystalline order in $D > 2$ tree-packing configurations at sufficiently high density of occupied sites. The work may also stimulate future investigations on more complex packing problems in lattices and complex networks.

\emph{Upper bound of occupation density}.---   
Consider a $D$-dimensional periodic hypercubic lattice with even side length $L$. There are $N=L^D$ lattice sites $i$, located at positions $\vec{\bm{r}}_i = (r_i^1, \ldots, r_i^D)$ with $r_i^d \in \{0, 1, \ldots, L-1\}$. Each lattice site has $2 D$ nearest neighbors; two sites $i$ and $j$ are nearest neighbors and are connected by a bond if  $[r_j^d - r_i^d \pm 1 ]_{L} = 0$ for one dimension $d$ and $[r_i^{d^\prime} - r_j^{d^\prime}]_{L}=0$ for all the other dimensions  $d^\prime$ (here $[m]_{n}$ means $m$ modulo $n$). The whole lattice contains two nested sublattices ($A$ and $B$) such that the nearest neighbors of a site in one sublattice all belong to the other sublattice. 
 
Suppose a microscopic configuration $\vec{\bm{c}}= (c_1, \ldots, c_N)$ with $c_i \in \{\textrm{empty}/0, \textrm{occupied}/1\}$ is free of any closed loop of occupied sites.  We now derive an upper bound on the number $N_1 \coloneq \sum_{i}  c_i$ of occupied sites.  Denote by $M_{2}$ the total number of bonds $(i, j)$ between nearest-neighboring occupied sites ($c_i + c_j=2$); similarly, $M_{1}$ counts the total number of bonds with only one occupied end site ($c_i + c_j = 1$) and $M_{0}$ is the total number of bonds with both end sites being empty ($c_i + c_j = 0$). Obviously, $M_{2} + M_{1} + M_{0} = D N$ with $D N$ being the total number of bonds in the periodic lattice; and $M_{1} + 2 M_{0} = 2 D ( N - N_1)$. In addition,  because each connected component of occupied sites is a tree, $M_{2} = N_1 - n_{\textrm{tree}}$ with $n_{\textrm{tree}}$ being the total number of such tree components~\cite{BeinekeVandell1997,Bau-Wormald-Zhou-2002}. From these three identities, we obtain that
\begin{equation}
N_1 \, = \,  \frac{D}{2 D - 1} N - \mathcal{E} \; , \quad \textrm{with} \, \, \,  \mathcal{E} \, = \, \frac{ M_0 + n_{\textrm{tree}}}{2 D - 1} \; .
\label{eq:N1}
\end{equation}

Since the gap $\mathcal{E} > 0$, Eq.~(\ref{eq:N1}) sets an upper bound for the occupation number $N_1$. We will further prove that, in the thermodynamic limit ($L \rightarrow \infty$), the minimum value of $\mathcal{E}$ is negligible in comparison with the system size $N$, so the occupation density $\rho \coloneq N_1/N$ of the hypercubic lattice can reach the maximum vale
\begin{equation}
\rho^{\textrm{max}} \, = \, \frac{D}{2 D - 1} \; , \quad \quad (L \rightarrow \infty) \; .
\label{eq:rhomax}
\end{equation}
 To minimize $\mathcal{E}$ and achieve maximum-density packing, we will try reducing the number of occupied tree components ($n_{\textrm{tree}} \rightarrow 0$) and try avoiding the nearest-neighboring sites having to be simultaneously empty ($M_0\rightarrow 0$).  
 
\begin{figure}
  \centering
  \subfigure[]{
    \includegraphics[width=0.45\linewidth]{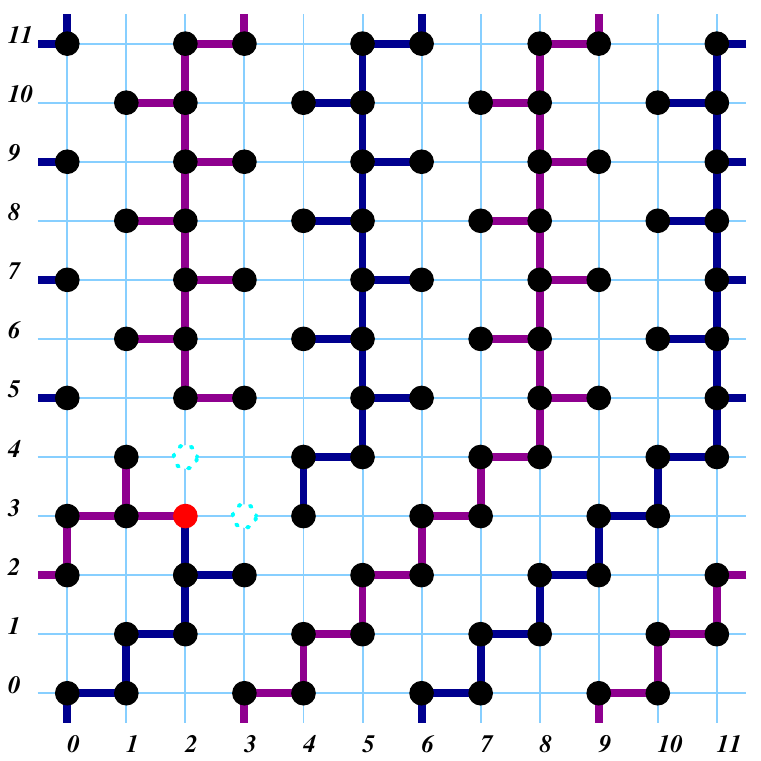}
    \label{fig:tree2D:a}
  }
  \subfigure[]{
    \includegraphics[width=0.45\linewidth]{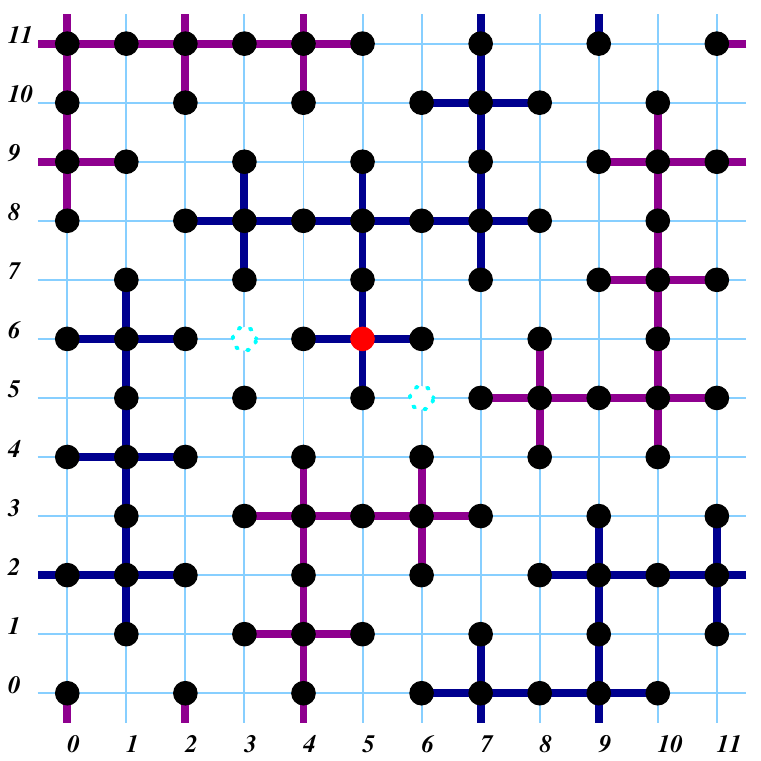}
    \label{fig:tree2D:b}
  }
  \caption{
    Two types of degenerate maximum tree-packing configurations for a periodic square lattice with $L = 12$. (a) Occupied sites equally distribute in the two square  sublattices. (b) One sublattice is  fully occupied and the other sublattice is sparsely occupied. Some initially occupied sites are later flipped (dashed open circles) to avoid loop formation.
  }
  \label{fig:tree2D}
\end{figure}

\emph{Square lattices}.---
Setting the side length of the periodic square lattice to be $L = 6 \ell_0$ with integer $\ell_0 \geq 2$, we find that there are two types of degenerate tree-packing configurations with maximum occupation number $N_1 = 2 N/3 - 1$ (density $\rho^{\textrm{max}} = 2/3$). Two example configurations for $L=12$ are shown in Fig.~\ref{fig:tree2D}.

In one type of maximum tree-packing configurations, every row of the lattice follows the same occupation pattern  ${\ldots}011011{\ldots}$ (Fig.~\ref{fig:tree2D:a}). We shift this pattern between two adjacent rows one lattice site either to the left or to the right almost randomly but ensuring that exactly two global loops of occupied sites will emerge in the lattice (the degree of degeneracy is approximately $2^{L-1}$). We break these two occupied loops by flipping two suitably chosen occupied sites, and then linking the resultant two occupied trees into a single tree component by flipping an empty site (see Appendix~\ref{app:2dsquare} for additional details). The occupied sites in such a maximum tree-packing configuration are equally distributed in the two sublattices and there is no symmetry-breaking. It might be possible to construct even more disordered maximum tree-packing configurations for square lattices~\cite{PikeZou2005,Ren-Yang-etal-2017}.

In the other type of degenerate configurations,  one sublattice $A$ is completely occupied while only $1/3$ of the other sublattice $B$ is occupied, so there is strong symmetry-breaking between the two sublattices (Fig.~\ref{fig:tree2D:b}). Every diagonal line (specified by $[x + y]_{L} = 2 l + 1$ with $l$ being an integer constant) of the sublattice $B$ follows the same occupation pattern ${\ldots}001001{\ldots}$; the pattern is shifted two lattice sites between two adjacent diagonal lines either along the $+x$ direction or along the $+y$ direction almost randomly, again requiring that exactly two global loops of occupied sites will be formed (the degree of degeneracy is approximately $2^{L/2-1}$). We flip two occupied sites to break these two loops and then connect the two resultant trees into a single occupied tree component by flipping an empty site (Appendix~\ref{app:2dsquare}). There is long-range crystalline order in all these final symmetry-broken packing configurations.

There are therefore two distinct phases of maximum tree-packing configurations in the thermodynamic limit. This same conclusion holds for the triangular lattice (Appendix~\ref{app:2dtriangle}). Since the sublattice-symmetric configurations are more abundant than the sublattice-symmetry-broken ones, the sublattice-symmetric phase plays the dominating role. Later we will show that this symmetric non-crystalline phase can be completely suppressed by adding another layer to the square lattice.

\begin{figure}
  \centering
  \subfigure[$z$ even]{
    \includegraphics[width=0.45\linewidth]{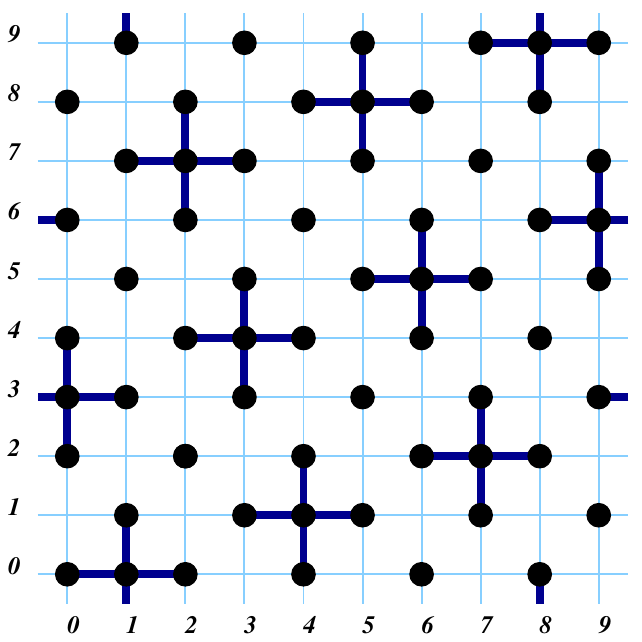}
  }
  \subfigure[$z$ odd]{
    \includegraphics[width=0.45\linewidth]{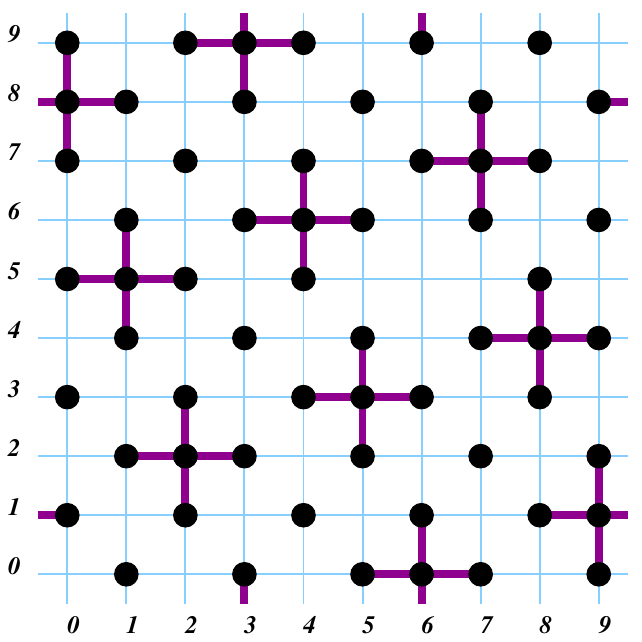}
  }
  \caption{
    An example maximum-density tree-packing configuration for periodic cubic lattice of side length $L = 10 \ell_0$ (here $\ell_0=1$), containing disconnected tree components of occupied sites  all along the $z$-direction. (a) Packing pattern for the $z=0,2,\ldots$ planes. (b) Packing pattern for the $z=1,3,\ldots$ planes. We can break all the global loops of occupied sites (caused by the periodic boundary conditions) by flipping $L^2/5$ occupied sites.
  }
  \label{fig:tree3D}
\end{figure}

\begin{figure}
  \centering
  \subfigure[]{
    \includegraphics[width=0.2\linewidth]{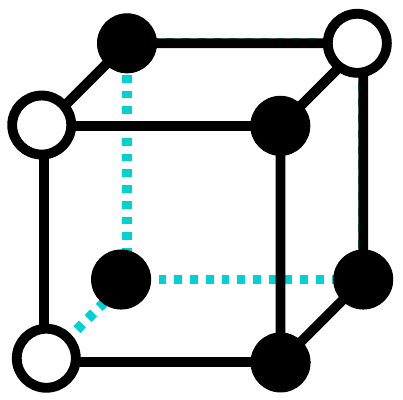}
    \label{fig:ecube:a}
  }
  \subfigure[]{
    \includegraphics[width=0.2\linewidth]{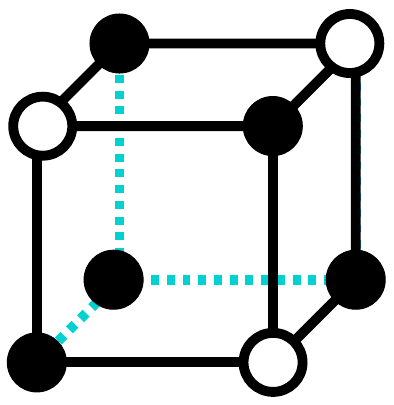}
    \label{fig:ecube:b}
  }
  \subfigure[]{
    \includegraphics[width=0.5\linewidth]{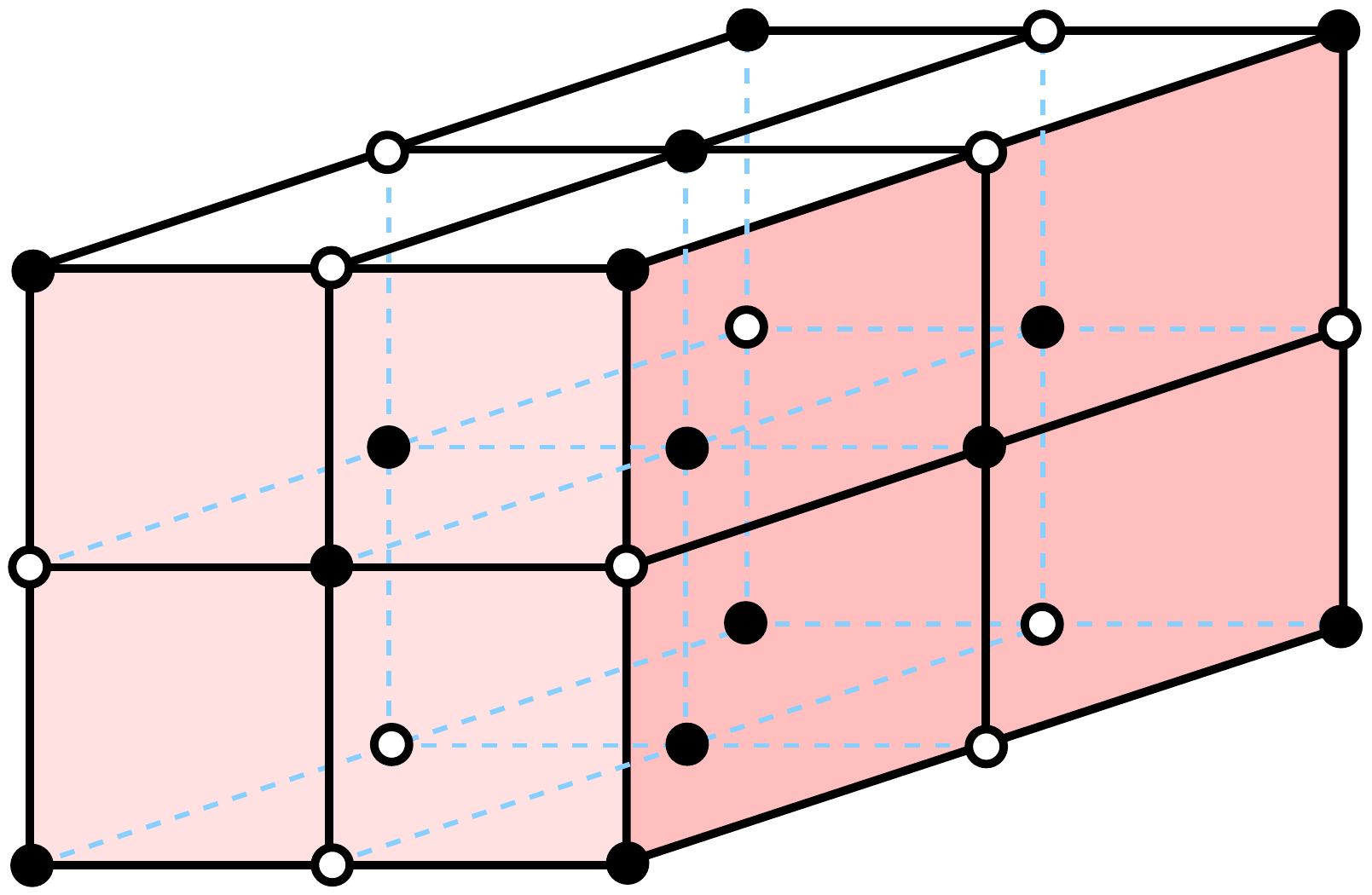}
    \label{fig:ecube:c}
  }
  \caption{
    At least three sites of an elementary $2\times 2\times 2$ cube must be empty to break all the possible closed loops of occupied sites within the cube. (a) Some of these empty sites are nearest neighbors. (b) All the empty sites belong to one sublattice. (c) A densest occupation pattern for a $3\times 3\times 3$ local region surrounding an occupied site at the center (this site and its six occupied nearest neighbors form a radius-unity Lee sphere).
  }
  \label{fig:ecube}
\end{figure}

\emph{Cubic lattices and beyond}.--- 
We first prove that the occupation density $\rho^{\textrm{max}}=3/5$ is attainable in the $D=3$ simple cubic lattice, assuming side length $L = 10 \ell_0$ ($\ell_0$ being an integer). We start by fully occupy the sublattice $A$ ($c_i = 1$ if the position vector $\vec{\bm{r}}_i = (x_i, y_i, z_i)$ satisfies $[x_i + y_i + z_i]_{2} = 0$).  For any site $j$ of the other sublattice $B$ ($[x_j + y_j+z_j]_{2}=1$), we initialize it to be occupied if $[x_j+2 y_j]_{5} = 1$ (otherwise $c_j = 0$) so that only $1/5$ of the sublattice is occupied. This simple rule leads to the packing patterns of Fig.~\ref{fig:tree3D} for the $xy$ planes with even and odd  $z$-coordinates, and the total number of occupied sites is $3 L^3/5$. Due to the periodic boundary conditions, there are a total number of $\mathcal{E} = L^2/5$ loops of occupied sites along the $z$-direction. We can simply flip $\mathcal{E}$ sites to break all these loops, leading to a tree-packing configuration with occupation density $\rho = 3/5-1/(5 L)$ which reaches $3/5$ as $L\rightarrow \infty$. The basic structural motif of such a tree-packing configuration is known as the Lee sphere of radius unity (Fig.~\ref{fig:ecube:c}) in the field of error-correcting codes~\cite{GolombWelch1970,HorakKim2018}.

We can easily reduce the occupation gap to $\mathcal{E}= L+2$ by slightly modifying the construction process. Sublattice $A$ if fully occupied as before. For the other sublattice $B$ we proceed in a layer-by-layer way. First, we initialize a site $i$ of the layer $[x_i+y_i+z_i]_L=1$ to be occupied if it satisfies in addition $[ 2 y_i+z_i]_{5} = 0$ (otherwise $c_i=0$), leading to an occupation pattern with $1/5$ of the sites of this layer being occupied. We then shift this occupation pattern two lattice bonds either along the $+x$ direction or along the $+y$ direction to initialize all the sites $j$ of the next layer $[x_j+y_j+z_j]_L=3$; and we repeat this same shifting process to initialize the other layers until all the sites of sublattice $B$ have been initialized. We choose the shifting direction at each layer as random as possible, only requiring that the occupied sites should form exactly two closed loops within each $xy$ plane. Finally we flip two occupied sites of each $xy$ plane to break these loops and then flip some empty sites to reduce the total number of occupied tree components (see Appendix~\ref{app:3dB} for details). The occupation number of the final tree-packing configuration is $N_1 = 3 L^3/5 - (L+2)$ and it is strongly sublattice-symmetry-broken by construction.

A natural question is to ask whether it is possible to achieve the maximum occupation density $3/5$ without breaking the symmetry between the two sublattices. The answer is negative. Let us explain why one sublattice $A$ must be almost fully occupied in any maximum-density tree-packing configurations. Consider an elementary $2\times 2 \times 2$ cube of eight sites. To ensure there is no closed loop of occupied sites, at least three of the eight sites must be empty. If some of these empty sites are nearest neighbors (and belong to different sublattices), then the cube contributes at least one empty bond whose two end sites are both empty (Fig.~\ref{fig:ecube:a}). Since the total number of such empty bonds satisfies $M_0 < 5 L+10$ (due to $\mathcal{E} \leq L+2$) in any maximum tree-packing configuration, while the total number of elementary cubes is of order $L^3$, we see that with probability approaching unity at $L \rightarrow \infty$ all the empty sites of an elementary cube belong to the same sublattice (Fig.~\ref{fig:ecube:b}). Since two nearest-neighboring elementary cubes share four sites (Fig.~\ref{fig:ecube:c}), by propagating this bias  property between the adjacent cubes, the occupation pattern of the whole lattice will be strongly biased such that almost all the empty sites belong to one sublattice $B$ and almost all the sites of the other sublattice $A$ are occupied.

Since the elementary $2\times 2\times 2$ cube is also the basic building block of higher-dimensional periodic  hypercubic lattices ($D\geq 4$), the above argument also holds for these systems. We therefore conclude that the maximum-density tree-packing configurations in $D\geq 4$ hypercubic lattices must all be sublattice-symmetry-broken and must all have long-range crystalline order. The maximum density (\ref{eq:rhomax}) can easily be achieved by employing again the $D$-dimensional Lee sphere of radius unity as the basic occupation motif (Appendix~\ref{app:D4p}). We also find that long-range crystalline order emerges in the maximum-density tree-packing configurations of the $D\geq 3$ body-centered hypercubic lattices (Appendix~\ref{app:bcc}). 

\emph{Two-layered square lattices}.---
Consider a two-layered square lattice with periodic boundary conditions in the $xy$ plane and open boundary condition along the $z$-direction ($N = 2 L^2$). We can easily derive that the total number of occupied sites of this system is $N_1 = \rho^{\textrm{max}} N - \mathcal{E}$,  with $\rho^{\textrm{max}} = 5/8$ and gap $\mathcal{E} = (M_0 + n_{\textrm{tree}})/4$. The maximum  occupation density $5/8$ can be achieved by completely occupying sublattice $A$ and fixing only $1/4$ of the sites (determined by $[y + 2 z]_{4} = 0$ for $z\in \{0, 1\}$) of the other sublattice $B$ to be occupied. Since we only need to flip $\mathcal{E} = L/2$ occupied sites to break all the resultant loops of occupied sites, we have $M_0 \leq 2 L$. When $L \rightarrow \infty$ almost all the $L^2$ elementary $2\times 2 \times 2$ cubes of this quasi-two-dimensional system takes the same  occupation pattern Fig.~\ref{fig:ecube:b}, leading to sublattice-symmetric-breaking and long-range crystalline order. This same conclusion obviously holds for multi-layered square lattice systems. The absence of sublattice-symmetric phase is qualitative difference with the one-layered square lattice system.

\emph{Conclusion and outlook}.--- 
In summary, we rigorously established that the maximum-density tree-packing configurations in $m$-layered ($m \geq 2$) square lattices and $D \geq 3$ simple and body-centered hypercubic lattices  are sublattice-symmetry-broken and have long-range crystalline order, while both the sublattice-symmetric phase and the crystalline phase are allowed in the single-layered two-dimensional square and triangular lattices. Our work extended the classical hard-core sphere packing problem to the more complicated tree-packing problem, confirming  that the topological constraint of $2$-core-absence can qualitatively affect the maximum-density packing configurations. These results also explain why there is a thermodynamic phase transition  at finite chemical potential in $D \geq 3$ but not in $D=2$~\cite{Zhou2026TreePacking}, and help bring new insights into the equilibrium properties of kinetically constrained spin models. 

In the near future we will investigate the possibility of a continuous phase transition in the multi-layered square lattice system at finite chemical potential. We will also  replace the global $2$-core-absence constraint with the local constraints of prohibiting closed loops within each local region of the lattice, to check  whether long-range crystalline order still persists in $D \geq 3$ and quasi-two-dimensional lattice systems. 

\vspace{0.5cm}

\emph{Acknowledgments}.---
This work was supported by the National Natural Science Foundation of China Grants No.~12247104, No.~T2541021  and No.~12447101. Numerical simulations were carried out at the HPC cluster of ITP-CAS.


%

\clearpage

\appendix
\setcounter{secnumdepth}{1}

\section{Maximum occupation number for periodic square lattices}
\label{app:2dsquare}

Here we describe how to construct the two types of maximum tree-packing configurations as exemplified in Fig.~\ref{fig:tree2D} of the main text. We assume the side length of the periodic square lattice $L = 6 \ell_0$ with integer $\ell_0 \geq 2$. The whole lattice is formed by two nested square sublattices $A$ and $B$. 
\begin{figure}[b]
  \centering
  \subfigure[]{
    \includegraphics[width=0.45\linewidth]{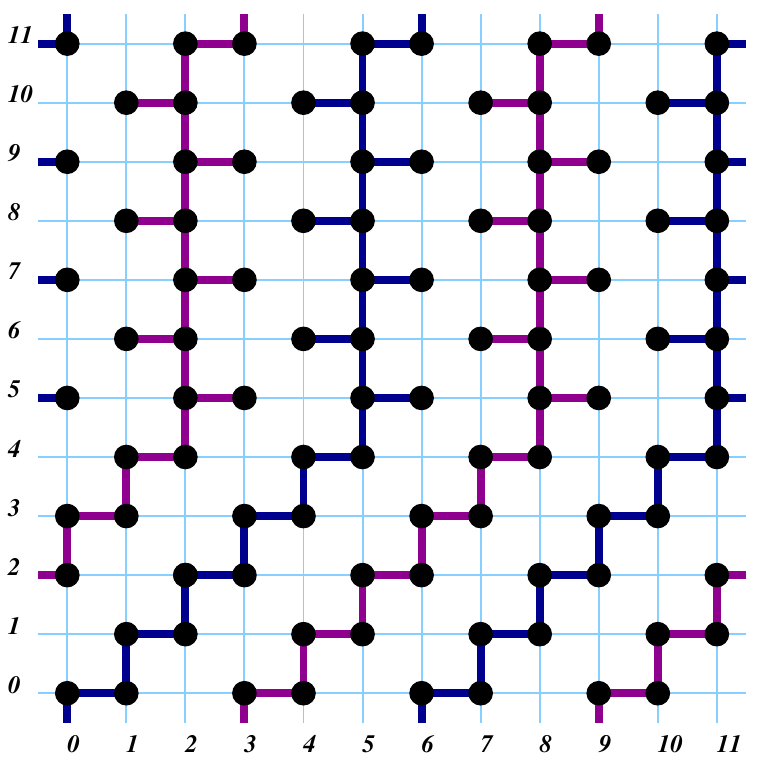}
    \label{fig:tree2D:sym}
  }
  \subfigure[]{
    \includegraphics[width=0.45\linewidth]{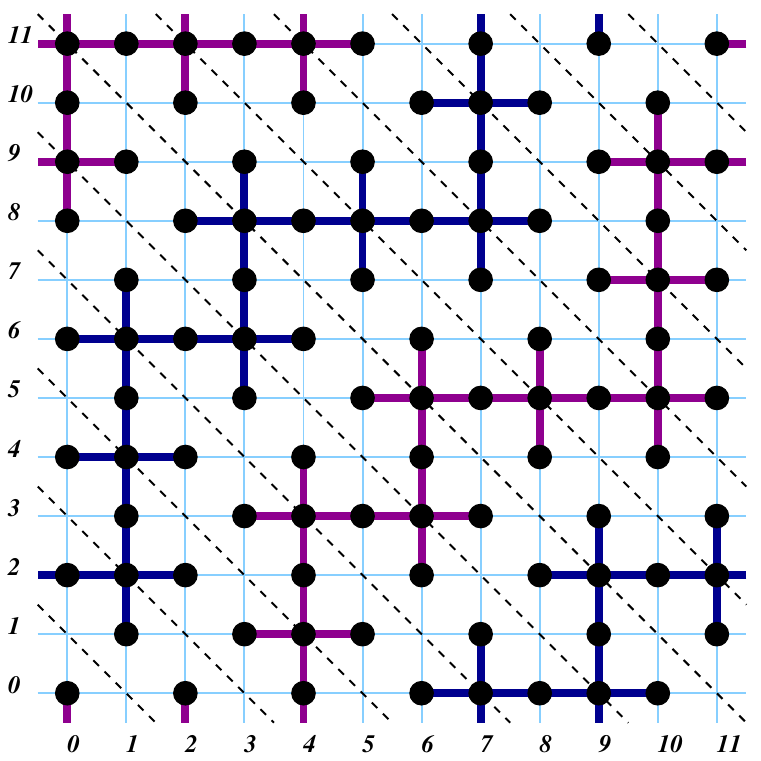}
    \label{fig:tree2D:order0}
  }
  \caption{
    Two ways of initializing a periodic square lattice. (a) The same repetitive occupation pattern ${\ldots}110110{\ldots}$ is shifted between adjacent rows along the $y$ direction. (b) The same repetitive occupation pattern ${\ldots}001001{\ldots}$ is shifted between adjacent lines (governed by $[x+y]_{L} = 2 l + 1$ with $l$ being constant) of the sublattice $B$.
  }
  \label{fig:tree2Db}
\end{figure}

To construct a maximum tree-packing configuration which does not break the symmetry between the two sublattices, we proceed row-by-row along the $y$ direction to get an initial configuration. First, the states of the sites in the first row ($y=0$) are initialized according to the repetitive pattern ${\ldots}110110{\ldots}$ (namely, two consecutively occupied sites are separated by an empty site, see Fig.~\ref{fig:tree2D:sym}). We then shift the occupation pattern of row $y$ (starting from $y=0$) one lattice side along the $+x$ direction or along the $-x$ direction and assign this shifted pattern to the sites of the next row ($y+1$). We repeat this shift-and-assign process to all the remaining rows, but ensuring that exactly two closed loops of occupied sites will be formed in the periodic lattice (Fig.~\ref{fig:tree2D:sym}). Under this closure constraint, the shifting direction at each row can be chosen as random as possible. The total number of occupied sites at this stage is exactly $2 N/3$. To break these two closed loops,  we flip a pair of second-nearest-neighboring occupied sites (one from each loop), such as the two sites at $(2,4)$ and $(3,3)$ of Fig.~\ref{fig:tree2D:sym}; and finally we flip an empty nearby site such as the one at $(2,3)$ to connect the two separate tree component into a single tree component, see Fig.~\ref{fig:tree2D:a} of the main text. The final total number of occupied sites is $N_1 = 2 N /3 - 1$. 

To construct a tree-packing configuration which contains the same maximum number of occupied sites $2 N /3 - 1$ but is strongly sublattice-symmetry-broken, we first fix all the sites of one sublattice $A$ to be occupied and then initialize the other sublattice $B$ in a line-by-line manner. Starting from the first line governed by $[x+y]_{L} = 1$, for which we initialize the sites according to the repetitive pattern ${\ldots}001001{\ldots}$ (Fig.~\ref{fig:tree2D:order0}). Then we shift this occupation pattern two lattice sites either along the $+x$ direction or along the $+y$ direction to initialize the second line $[x+y]_{L}=3$. We repeat this shift-and-assign process to initialize all the $L/2$ lines of sublattice $B$, at each step choosing the shifting direction as randomly as possible, but again requiring that exactly two global loops of closed sites will emerge in the whole periodic lattice (Fig.~\ref{fig:tree2D:order0}). We then break these two loops by flipping two suitably chosen sites (for example, the sites at $(3, 6)$ and $(6, 4)$ of Fig.~\ref{fig:tree2D:order0}), and then flip an empty site (say, the one at $(5,6)$) to link the resultant trees into a single tree component. The final tree-packing configuration is shown in Fig.~\ref{fig:tree2D:b} of the main text.

\section{Maximum occupation number for periodic triangular lattices}
\label{app:2dtriangle}

\begin{figure}[b]
  \centering
  \subfigure[]{
    \includegraphics[width=0.45\linewidth]{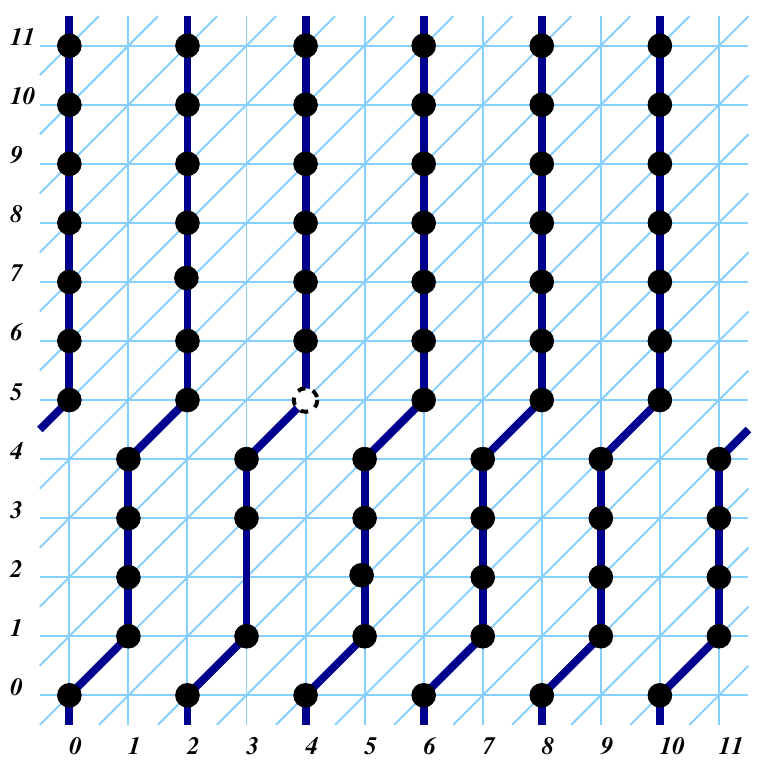}
    \label{fig:triangleA}
  }
  \subfigure[]{
    \includegraphics[width=0.45\linewidth]{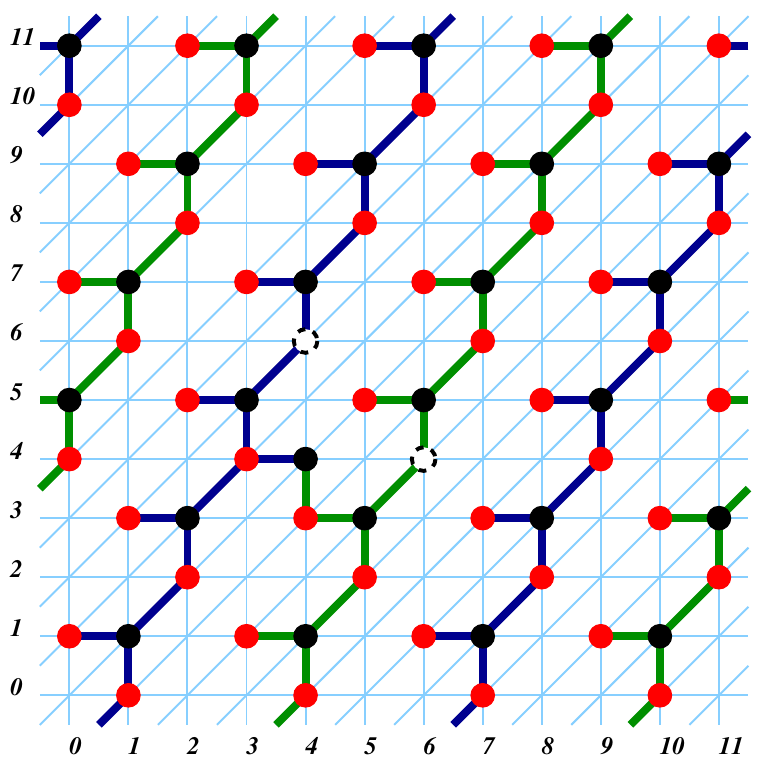}
    \label{fig:triangleB}
  }
  \caption{
    Two maximum tree-packing configurations for a periodic triangular lattice of side length $L=12$. (a) The occupied sites are equally distributed in the three nested triangular sublattices. (b) All the sites (red) of one sublattice are occupied, $1/2$ of the sites (black) of another sublattice are occupied, and all the sites of the third sublattice are empty.  Notice that the lattice is compressed to fit a $L\times L$ square region of the $xy$ plane, with the vertical $y$-axis  corresponding to the $(\cos\frac{2 \pi}{3}, \sin\frac{2 \pi}{3})$ direction of the original lattice. Periodic boundary conditions are imposed on the horizontal $x$-axis and the vertical $y$-axis of this compressed representation, and each site has exactly six nearest neighbors.
  }
  \label{fig:trianglepattern}
\end{figure}

We consider a two-dimensional  triangular lattice with periodic boundary conditions along the $x$-direction and along the $(\cos\frac{2\pi}{3}, \sin\frac{2\pi}{3})$ direction, see Fig.~\ref{fig:trianglepattern} for a compressed representation of the triangular lattice in the $xy$ plane. The number $L$ of lattice sites in both directions is a multiplier of three ($L = 3 \ell_0$), so the whole lattice is an entanglement of three triangular sublattices. The total number of lattice sites is $N = L^2$. The total number of elementary triangles in the periodic lattice is $2 N$. 

Suppose there are $N_1$ occupied sites and $M_2$ pairs of occupied nearest neighbors in a microscopic tree-packing configuration $\vec{\bm{c}}$ of $n_{\textrm{tree}}$ tree components. We have $M_2 =  N_1 - n_{\textrm{tree}}$ as a global property. Locally, for every elementary triangle of the lattice, at most two of its three sites can be occupied simultaneously, so there is at most one pair of occupied nearest neighbors. If we denote by $n_1$ the number of occupied sites of an elementary triangle and $m_2$ the number of pairs of occupied nearest-neighboring sites, then $n_1 = m_2 + 1$ if at least one of the sites of the triangle is occupied, otherwise  $n_1=m_2=0$ (all the three sites are empty). Let us sum up over all the elementary triangles of the lattice. Because each site is shared by six triangles and each lattice bond is shared by two triangles, we have
\begin{equation} 
  \begin{aligned}
    6 N_1 \, & = \, 2 M_2 + 2 N - \Delta_0  \\
    & = 2 N_1 - 2 n_{\textrm{tree}} + 2 N  - \Delta_0 \; ,
  \end{aligned}
  \label{eq:triangleproperty}
\end{equation}
where $\Delta_0$ counts the total number of empty triangles (all the three sites of such a triangle are empty). This means that
\begin{equation}
  N_1 \, = \, \frac{N}{2} - \mathcal{E} \; , \quad \textrm{with} \, \, \,
  \mathcal{E} \, = \, \frac{2 n_{\textrm{tree}} + \Delta_{0}}{4} \; .
  \label{eq:N1bound}
\end{equation}

To achieve the global maximum number of occupied sites, none of the triangles should be completely empty ($\Delta_0 = 0$) and there should be a minimum number of tree components ($n_{\textrm{tree}}=2$). Then $N_1 = N/2 - 1$ and the gap is the minimum ($\mathcal{E} = 1$). Indeed there are many ways to achieve this global maximum of occupied sites.

We can occupy the lattice row by row (Fig.~\ref{fig:triangleA}). First occupy every second site of the first row ($y=0$) to get a ${\ldots}0101{\ldots}$ periodic pattern. Then for the next row ($y=1$) we shift this occupation pattern either along the $(\cos\frac{\pi}{3}, \sin \frac{\pi}{3})$ direction or the $(\cos \frac{2 \pi}{3}, \sin\frac{2 \pi}{3})$ direction with equal probability; and we continue this random shifting process iteratively to other rows. There is only one global constraint, that is, after all the sites have been assigned a state in this way, the occupied sites should form exactly one loop. There is therefore high degree of degeneracy in the maximum tree-packing configurations. To break the single global loop of occupied sites, we can simply flip an occupied site back to be empty. It is easy to check that the occupied sites are equally distributed in the three nested sublattices of this periodic triangular lattice. The occupied sites do not show no long-range crystalline order in the periodic triangle lattice.

We can also get  strongly sublattice-symmetry-broken tree-packing configurations of maximum occupation number $N_1 = N/2-1$ by slightly modifying the construction process (Fig.~\ref{fig:triangleB}). We first fix all the sites of one nested triangular sublattice to be occupied and all the sites of another triangular sublattice to be empty. For the remaining sublattice, we start from a randomly chosen site $i$ of this sublattice and initialize it to be occupied, and then we iteratively initialize the next site $j$ along the $(0,1)$ direction (the $(\cos \frac{3 \pi}{8}, \sin\frac{3\pi}{8})$ direction in the compressed $xy$ plane of Fig.~\ref{fig:triangleB}) to be occupied, leading to a single global loop of occupied sites (because of the periodic boundary condition). We can flip a randomly chosen site of this occupied loop back to be empty to get a global tree component. All the other sites of this sublattice are set to be empty. There is long-range crystalline order in the occupation pattern of this maximum tree-packing configuration.

\section{Reducing the gap of occupation number in periodic cubic lattice}
\label{app:3dB}

The maximum-density tree-packing configurations obtained by following the rule of Fig.~\ref{fig:tree3D} are all straight along the $z$ direction and there are no turnings along the tree stem.  Now we demonstrate that by simply introducing some turnings along the tree stem, more sites can be occupied and the gap of occupation number can be reduced from $\mathcal{E} = L^2/5$ to $\mathcal{E} = L + 2$. We assume the side length of the periodic simple cubic lattice is $L = 10 \ell_0$ with $\ell_0 \geq 2$ ($L=20, 30, \ldots$). For the sites $i$ of  sublattice $A$ which are governed by $[ x_i + y_i + z_i ]_{2} = 0$, again we fix them to be occupied ($c_i = 1$). For the sites $j$ of the other sublattice $B$ (satisfying $[ x_j + y_j + z_j ]_{2} = 1$), we proceed layer-by-layer as follows, starting from the first layer which is governed by $[ x_j + y_j + z_j ]_{L} = 1$.

\begin{figure}
  \centering
  \includegraphics[width=1.0\linewidth]{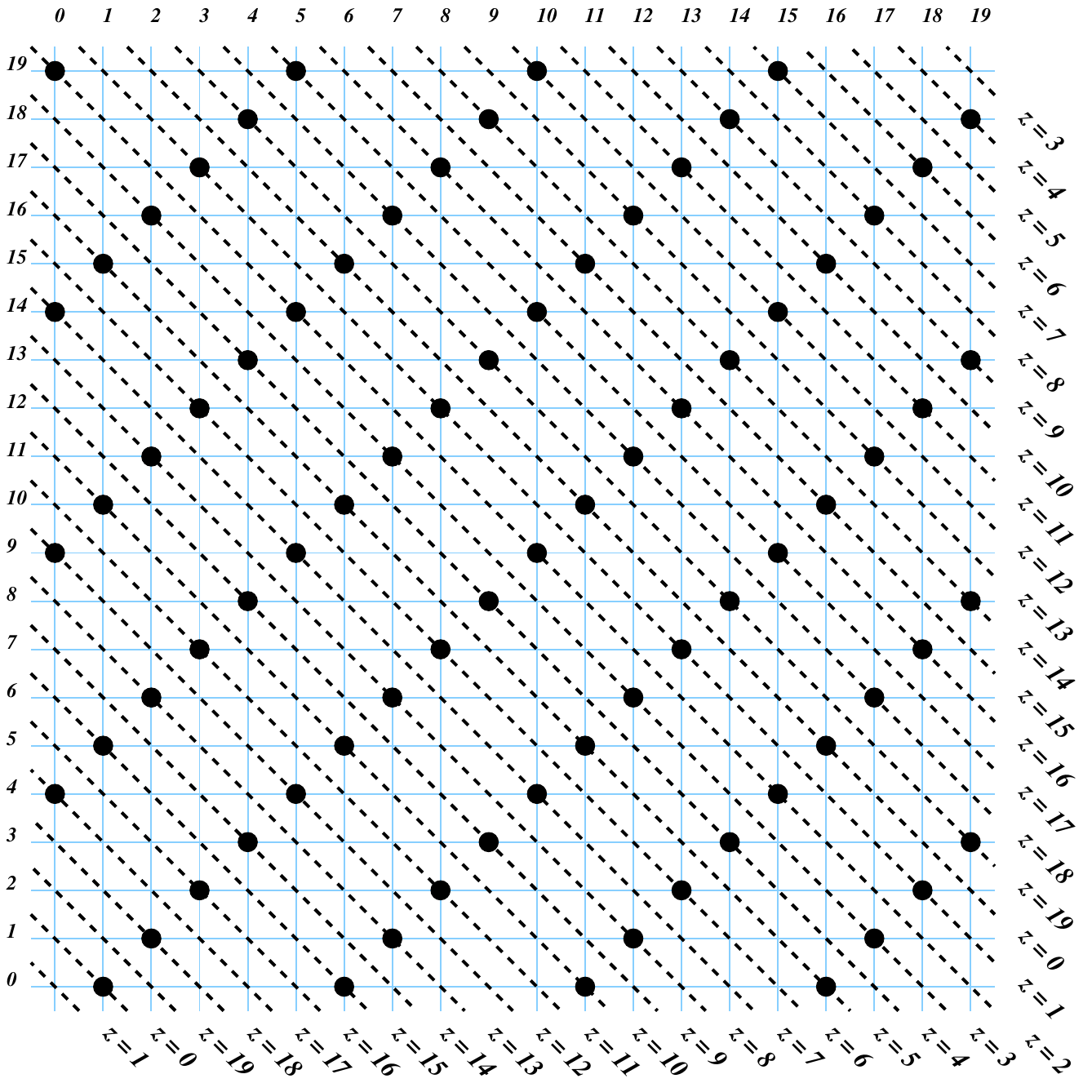}
  \caption{
    An occupation pattern for the sites in layer $1$ of the sublattice $B$ of a periodic cubic lattice of side length $L=20$. The sites of this layer are governed by $[x+y+z]_{L} = 1$; they are projected to the $xy$ plane, with the different $z$ coordinate values indicated by different dashed lines.
  }
  \label{fig:layer3Dproj}
\end{figure}

For a site $(x_j, y_j, z_j)$ located on this first layer, we set its state to be occupied ($c_j=1$) only if its coordinates satisfy $[ 2 y_j + z_j ]_{5} = \alpha$ with $\alpha \in \{0, 1, 2, 3, 4\}$ being a fixed constant (if $[ 2 y_j + z_j ]_{5} \neq \alpha$ we set $c_j = 0$). Different values of the constant $\alpha$ lead to different degenerate packing patterns of this layer. As a concrete example, let us choose $\alpha = 0$, then the occupied sites of this first layer of a periodic cubic lattice with length $L=20$ are $(1,0,0)$,  $(16, 5, 0)$,  $(18,2,1)$,  $(13,7,1)$,  $(15,4,2)$,  $(10,9,2)$,  and so on. The projections of these occupied sites on the $xy$ plane are shown in Fig.~\ref{fig:layer3Dproj}. This occupation pattern has three interesting properties: (a) the occupied sites are evenly distributed along two mutually orthogonal sets of lines $[ x + y ]_{L} = [1-z]_{L}$ and $[ x-y ]_{5}=[1-\alpha]_{5}$; (b) adjacent occupied sites along each diagonal line $[x+y]_{L}=[1-z]_{L}$ are separated by four lattice sites between them along this line; (c) adjacent occupied sites along each of the other set of diagonal lines $[ x-y]_{5} = [1-\alpha]_{5}$ are not separated by other lattice sites along this line but their $z$ coordinates differ by two in the periodic lattice.

\begin{figure}
  \centering
  \subfigure[$z=1$]{
    \includegraphics[width=0.9\linewidth]{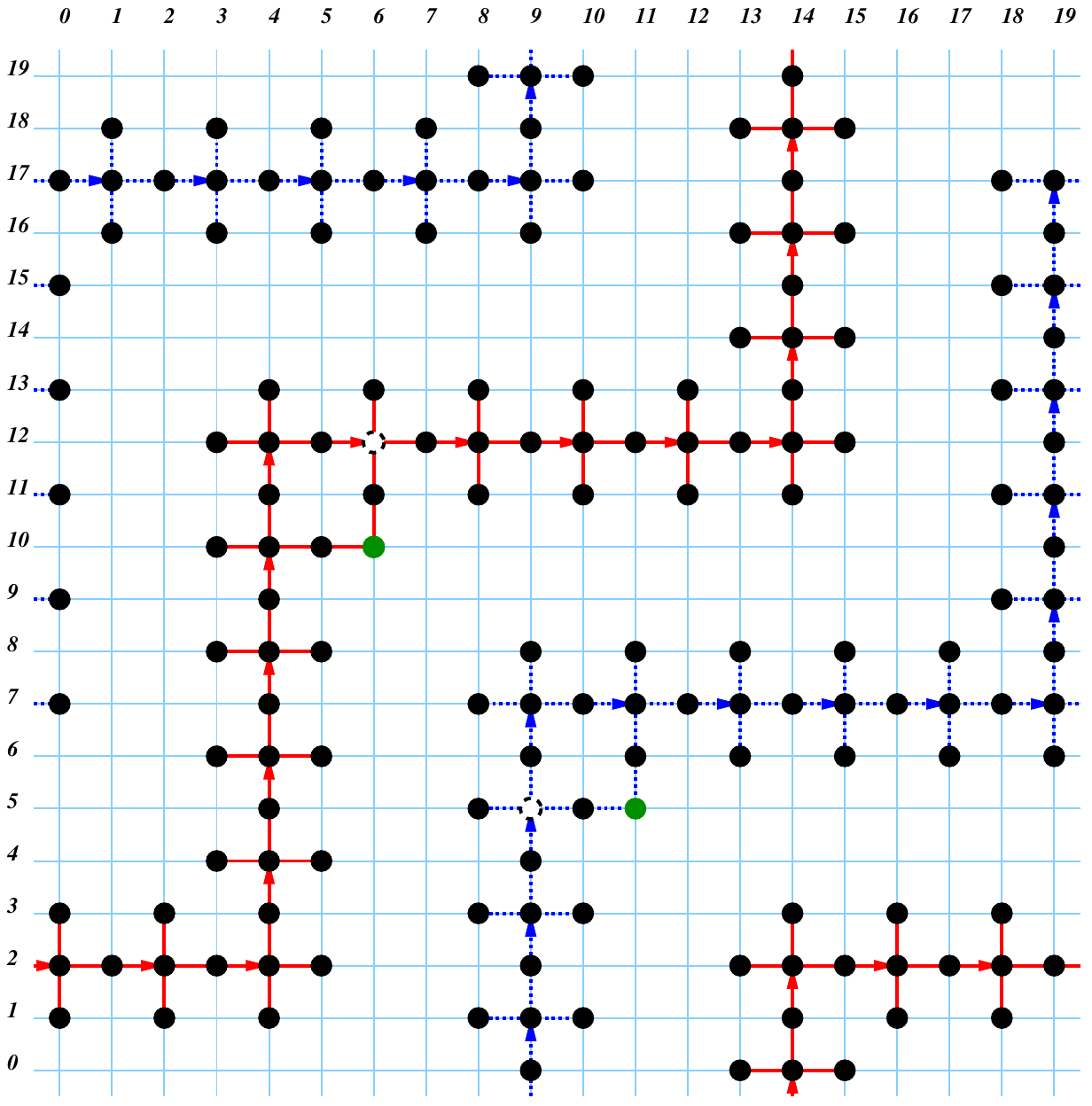}
    \label{fig:break3dz1}
  }
  \subfigure[$z=0$]{
    \includegraphics[width=0.9\linewidth]{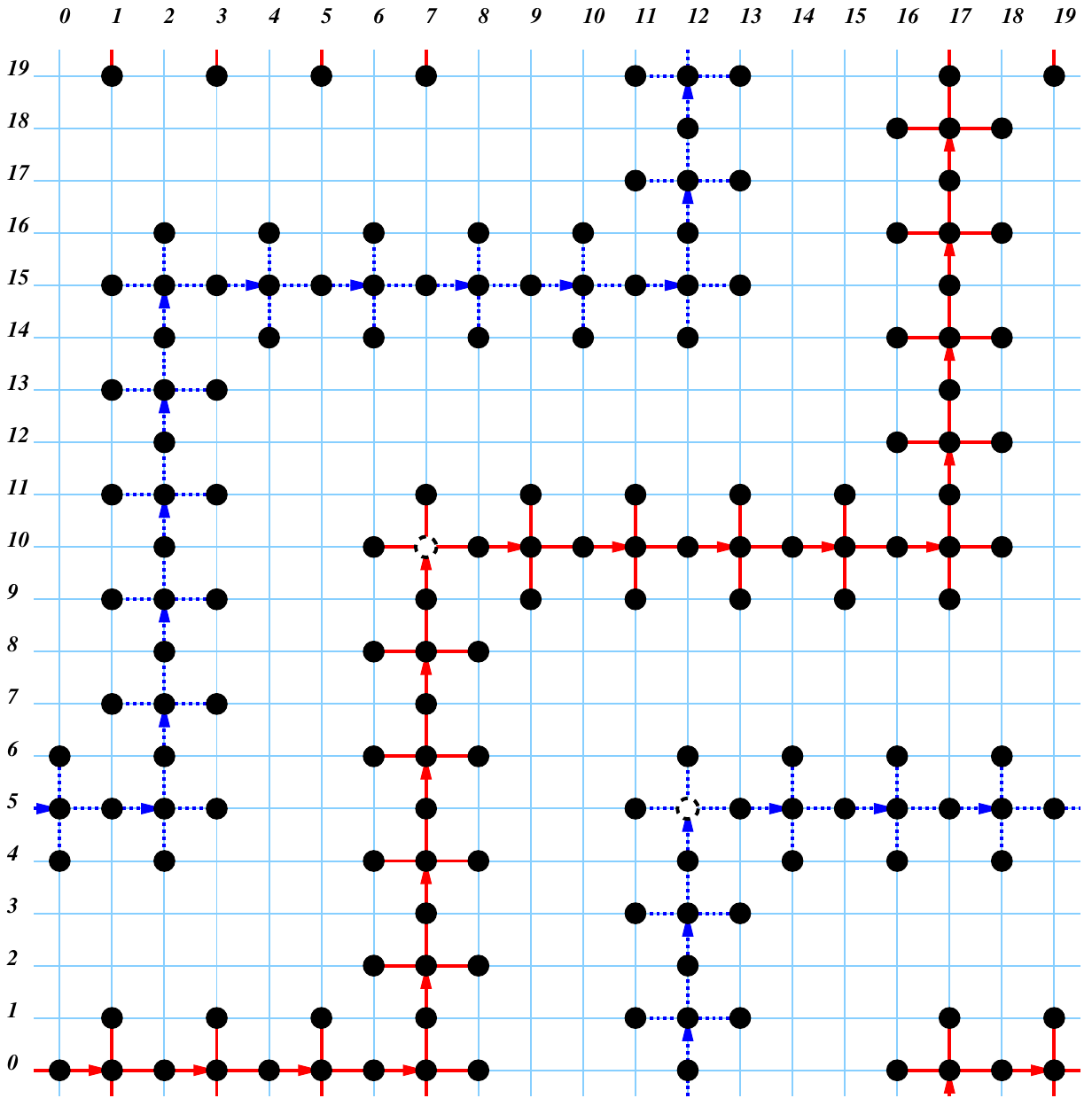}
    \label{fig:break3dz0}
  }
  \caption{
    Formation of two closed loops of occupied sites in each $xy$ plane of the periodic cubic lattice (side length $L=20$). Two planes at $z=1$ (a) and at $z=0$ (b) are shown as examples. Open dashed circles denote sites that were initialized to be occupied but are now flipped to be empty. The two filled green sites at $(6,10,1)$ and $(11,5,1)$ in (b) were initialized to be empty but are now flipped to be occupied. 
  }
  \label{fig:break3d}
\end{figure}

After we have assigned an occupation pattern for the first layer, the occupation pattern of the second layer $[x_j+y_j+z_j]_{L} = 3$ is obtained by either shifting the occupation pattern of the first layer along the $+x$ direction or along the $+y$ direction. Following this same shifting strategy, we assign an occupation pattern for the ($p+1$)-th layer (specified by $[x_j + y_j+z_j]_{L} = (2 p +1)$) by shifting the occupation pattern of the $p$-th layer (specified by $[x_j+y_j+z_j]_{L} = (2p -1)$) either along the $+x$ direction or along the $+y$ direction, for all the  layers indexed by $p$ up to the top layer with index $p = L/2 = 5 \ell_0$. The shifting direction ($+x$ or $+y$) at each layer $p$ can be chosen with considerable degree of freedom; we only require that, after all the occupied sites of the whole lattice have been specified in this way, there will be exactly two loops of occupied sites in each $xy$ plane (Fig.~\ref{fig:break3d}). The total number $S_{+x}$ of $+x$ shifts of all the $5 \ell_0$ layers must therefore be a multiplier of five (namely $S_{+x} = 5 s_{+}$ with $s_{+}$ being a positive integer, $1 \leq s_{+x} < \ell_0$), and furthermore  $s_{+}$ and $\ell_0$ must not have a common divisor other than unity. One simple allowed shifting pattern would be to shift along the $+x$ direction five steps ($s_{+}=1$) and shift along the $+y$ direction for the remaining steps. The example shown in Fig.~\ref{fig:break3d} corresponds to another shifting pattern (first three steps along the $+x$ directions, then five steps along the $+y$ direction, and finally two steps along the $+x$ direction again). 

Since now each $xy$ plane contains two closed loops of occupied sites, we need to change the states of some occupied sites back to the empty state to break all these loops. By choosing these $1\rightarrow 0$ flipping positions carefully, we can also flip some other empty sites to the occupied sites to maximize the total number of occupied sites. There are many degenerate ways of achieving this goal; for concreteness we will only describe one specific implementation as follows. We start from the $xy$ plane with $z=0$ and pick an occupied corner site at an  $\Gamma$-shaped turning of each of the two closed loops (e.g., sites $(7,10,0)$ and $(12,5,0)$ in Fig.~\ref{fig:break3dz0}) and flip it to be empty. After such an occupied site $(x_i, y_i, 0)$ has been flipped,  we then flip an occupied site $([x_i-1]_{L}, [y_i+2]_{L}, 1)$ (or site $[x_i-3]_{L}, y_i, 1)$) of the next $xy$ plane ($z=1$) to be empty to break a closed loop of this plane, and in addition we flip an empty site $j$ at position $( [x_i-1]_{L}, [y_i-1]_{L}, 1)$ of this $xy$ plane to be occupied (Fig.~\ref{fig:break3dz1}). It is easy to check that this latter flipping leads to the formation of a new short loop of occupied sites, which involves both site $j$ and another occupied site $k$ located at $([x_i-1]_{L}, [x_i-1]_{L}, 2)$ of the $z=2$ $xy$ plane. Similar to the site $i$ of the $z=0$ plane, this occupied site $k$ at the $z=2$ plane is also a corner site of a closed loop of this $xy$ plane. Therefore, we can simply flip site $k$ to be empty, and then repeat the above-mentioned flipping actions at the site $([x_k-1]_{L}, [y_k+2]_{L}, z_k+1)$ (or the site $([x_k-3]_{L}, y_k, z_k+1)$) and the site $([x_k-1]_{L}, y_k, z_k+1)$. We stop this repeated refinement process as it reaches the top even $xy$ plane at $z=L-2$. It is easy to check that the resultant  occupation pattern of the whole lattice is a forest free of any loop of occupied sites. The total number of occupied sites in the final tree-packing configuration is $N_1 = 3 L^3 /5 - (L + 2)$.

It is natural to ask whether this gap $\mathcal{E} = L+2$ of occupation number can be further reduced. We believe that when the side length $L$ is long enough, the answer is definitely positive. By arranging the occupied sites of the sparse sublattice $B$ to be more irregular so that the occupied tree components can have many different shapes and sizes, we may be able to bring $\mathcal{E}$ much closer to zero. This is an open issue of global optimization (maybe simulated annealing or message-passing algorithms will help), but a general analytical construction appears to be quite non-trivial.

\section{Periodic hypercubic lattices}
\label{app:D4p}

We now extend our discussion on the simple cubic lattices to $D \geq 4$ simple hypercubic lattices. We prove that there exist tree-packing configurations of the  periodic hypercubic lattice whose occupation density attains the maximum value $\rho^{\textrm{max}} = D/(2 D - 1)$ at the thermodynamic limit $L\rightarrow \infty$. For simplicity, we assume the lattice side length $L = 2 ( 2 D - 1) \ell_0 $ with $\ell_0$ being an integer. 

First, we fix all the sites $i$ of sublattice $A$ to be occupied ($c_i = 1$ if $\bigl[\sum_{d=1}^{D} r_i^d \bigr]_{2} = 0$), and initialize the states of all the sites $j$ of the other sublattice $B$ to be empty ($c_j=0$ if $\bigl[\sum_{d=1}^{D} r_j^d\bigr]_{2}=1$). Then we flip all those sites $k$ of sublattice $B$ whose coordinates satisfy the additional constraint of $\bigl[ \sum_{d=1}^{D-1} d \, r_k^d\bigr]_{(2 D -1)} = 0$ to the occupied state ($c_k=1$). After this flipping process, the total number of occupied sites is exactly $\rho^{\textrm{max}} N$.

It is easy to verify that, if a site $k$ of sublattice $B$ is occupied, all its nearest neighbors within the sublattice $B$ which have Euclidean distance $\sqrt{2}$ to site $k$ must all be empty, and exactly two of its next-nearest-neighbors within the sublattice $B$ are also occupied (these two occupied sites are respectively located above and below site $k$ along the $D$-th coordinate direction). Therefore a total number of $\mathcal{E} = L^{D-1}/(2 D - 1)$ closed loops of occupied sites have formed in the periodic lattice along the $D$-th coordinate direction. To break all these loops, we can simply flip a randomly chosen site of each loop back to be empty. The occupation density of the resulting tree-packing configuration is $\rho = \rho^{\textrm{max}} - N^{-1/D}/( 2D - 1)$. 

It is possible to reduce the occupation number gap $\mathcal{E}$ from the above-mentioned $O(L^{D-1})$ to $O(L^{D-2})$, following the same layer-shifting strategy of Appendix~\ref{app:3dB}. Starting from  all the sites of sublattice $B$ being empty, we may first flip some sites $k$ of the first layer (hyperplane) as specified by $\bigl[ \sum_{d=1}^{D} r_k^d \bigr]_{L} = 1$. We choose to flip all the sites $k$ of this layer to be occupied ($c_k=1$) if their coordinates in addition satisfy $\bigl[ \sum_{d=1}^{D-1} d r_k^d \bigr]_{(2 D-1)} = 0$. This leads to a regular occupation pattern with $1/(2 D-1)$ of the sites of this layer being occupied. We then shift this occupation pattern two lattice bonds either along the $D$-th coordinate direction or along the first ($d=1$) coordinate direction and assign this pattern to the next layer of the sublattice $B$ (which is specified by $\bigl[ \sum_{d=1}^{D} r_k^d \bigr]_{L} =3$). We apply this shift-and-assign process to all the remaining layers of  sublattice $B$. There is considerable degree of freedom to choose between the two shifting directions; the only requirement is that exactly two closed loops of occupied sites should emerge in each two-dimensional plane spanned by the first and the $D$-th coordinate directions. We then need to flip at most $\mathcal{E} = 2 N^{D-2}$ occupied sites back to the empty state to break all these closed loops.

\section{ Periodic body-centered cubic lattices}
\label{app:bcc}

A body-centered cubic lattice is formed by two nested simple cubic sublattices. Under the periodic boundary conditions, each site of such a lattice has eight nearest neighbors. The two sublattices are connected by the bonds between the nearest-neighboring sites. Following the same reasoning process of the main text, we obtain that the total number $N_1$ of occupied sites is
\begin{equation}
  N_1 \, = \, \frac{4 N}{7} - \mathcal{E} \; , 
  \quad \textrm{with}\, \, \,
  \mathcal{E} \, = \, \frac{M_0 + n_{\textrm{tree}}}{7} \; .
  \label{eq:bccN1}
\end{equation}
We now prove that the maximum occupation density $\rho^{\textrm{max}} = 4/7$ as indicated by the above expression is indeed attainable in the thermodynamic limit. For simplicity we assume the lattice side length $L = 14 \ell_0$. The total number of sites is $N = 2 L^3$. We assume the sites of the sublattice $B$ are located at positions $(x, y, z)$ with $x$, $y$ and $z$ all being integer, while the sublattice $A$ is shifted with respective to sublattice $B$ by an displacement $1/2$ along all the three coordinate directions.

We fix all the sites $i$ of sublattice $A$ to be occupied ($c_i = 1$) and initialize all the sites $j$ of sublattice $B$ to be empty ($c_j=0$). Then we flip all the sites $k$ of sublattice $B$ to be occupied if (and only if) their integer coordinates satisfy $[x_k+2 y_k + 3 z_k]_{7} = 0$, so that the occupation density within this sublattice is exactly $1/7$. The total number of occupied sites at this stage is then exactly $4 N / 7$.  It is easy to check that, because of the periodic boundary conditions,  a total number of $\mathcal{E} = L^2/7$ closed loops of occupied sites are formed in the lattice, each of which is along the $(-\frac{1}{\sqrt{3}}, \frac{1}{\sqrt{3}},\frac{1}{\sqrt{3}})$ direction. We can break all these closed loops by flipping one site of each loop back to the empty state. The occupation density is $4/7$ as the side length $L \rightarrow \infty$.

We now prove that in the limit of $L\rightarrow \infty$, symmetry between the two sublattices $A$ and $B$ must be strongly broken in any maximum-density tree-packing configuration of the lattice. The key point of this proof is that the number $M_0$ of bonds with both incident sites being empty must be at most of order $O(L^2)$ in such a maximum-density tree-packing configuration, then as $L\rightarrow \infty$ almost all the $O(L^3)$ bonds of the lattice are linking between two occupied sites or between an occupied site and an empty site. 

\begin{figure}
  \centering
  \includegraphics[width=0.5\linewidth]{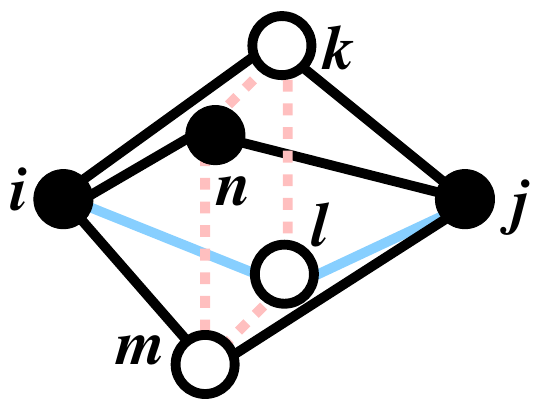}
  \caption{
    Elementary structure of a body-centered cubic lattice. The sites $i$ and $j$ belong to the cubic sublattice $A$ and the four sites $k$, $l$, $m$, and $n$ belong to the other cubic lattice $B$. Solid lines indicate the bonds between nearest-neighboring sites; the dashed lines indicate an elementary square of the sublattice $B$ (there is no bond between the four involved sites $k$, $l$, $m$, $n$).
  }
  \label{fig:bccbasic}
\end{figure}

Consider an elementary structure shown in Fig.~\ref{fig:bccbasic} formed by two  sites ($i$ and $j$) of one sublattice $A$ and four sites ($k$, $l$, $m$, $n$) of the other sublattice $B$. The sites $k$, $l$, $m$, $n$ are located on an elementary $2\times 2$ square within the sublattice $B$, and they are the common nearest neighbors of the other two sites $i$ and $j$. Since no closed loop of occupied sites is allowed, these six sites can not all be occupied. If one of the four sites (say $k$) of sublattice $B$ is empty, then with probability approaching unity, the two sites $i$ and $j$ of sublattice $A$ will both be occupied (because the two end sites of a bond are very unlikely to be simultaneously empty); and consequently at least two other sites (say $l$ and $m$) of the $2\times 2$ square will also be empty to avoid forming a closed loop of occupied sites with the occupied sites $i$ and $j$. The $2\times 2$ square of sublattice $B$ therefore contains at least three empty sites $k$, $l$, and $m$.

Notice each of these three empty sites is shared by six $2\times 2$ elementary squares of  sublattice $B$. By repeating the above reasoning process, we see the sites of sublattice $A$ that are connected to these squares must all be occupied with probability approaching unity. This will again bring in more $2\times 2$ elementary squares of sublattice $B$ containing at least three empty sites. Following this bias propagation process, finally we will find that almost all the sites of  sublattice $A$ must be occupied while a major fraction (about $6/7$) of the sites of sublattice $B$ must be empty. In other words, long-range crystalline order is unavoidable in the maximum-density tree-packing configurations. 

Since the structural motif shown in Fig.~\ref{fig:bccbasic} is also the basic building block of the $D\geq 4$ body-centered hypercubic lattices, the conclusion can be readily extended to these higher-dimensional systems.

\end{document}